\pdfoutput=1
\documentclass[conference]{IEEEtran}

\usepackage{cite}
\usepackage{microtype}
\usepackage{booktabs}
\usepackage{array}
\usepackage{float}
\usepackage{amsmath,amssymb,amsthm}
\usepackage{algorithm}
\usepackage[noend]{algpseudocode}
\usepackage{listings}
\usepackage{xcolor}
\usepackage{tikz}
\usetikzlibrary{arrows.meta,positioning,calc,fit,backgrounds,shapes.geometric}
\usepackage[hyphens]{url}
\usepackage[scaled=0.9]{helvet}
\usepackage[hidelinks]{hyperref}
\hypersetup{pdftitle={Holding the Ground: Context-Grounded, Closed-Loop LLM Orchestration of Endpoint Security Through AI-Free Agents},pdfauthor={Daniel Kwaku Ntiamoah Addai; Samuel Teming Amoako; Kingsley Albert Egyir},pdfkeywords={endpoint security, vulnerability management, configuration hardening, living off the land, logging, LLM agents, closed-loop remediation}}

\definecolor{sbnavy}{HTML}{1F3A5F}
\definecolor{sbsteel}{HTML}{4F7CAC}
\definecolor{sbpale}{HTML}{E3EBF5}
\definecolor{sbgray}{HTML}{F0F0F0}
\definecolor{sbmid}{HTML}{8C8C8C}
\definecolor{sbdark}{HTML}{2B2B2B}
\tikzset{
  sbbox/.style={draw=sbnavy,rounded corners=1.5pt,fill=white,align=center,inner sep=2pt,text=sbdark,line width=0.5pt},
  sbllm/.style={sbbox,fill=sbpale,line width=0.8pt},
  sbstore/.style={draw=sbmid,fill=sbgray,align=center,inner sep=2pt,text=sbdark,line width=0.5pt},
  sbagent/.style={draw=sbdark,fill=white,align=center,inner sep=2pt,rounded corners=0.5pt,line width=0.5pt},
  sbcmd/.style={-{Stealth[length=1.5mm,width=1.1mm]},draw=sbnavy,line width=0.55pt},
  sbresp/.style={-{Stealth[length=1.5mm,width=1.1mm]},draw=sbsteel,line width=0.6pt,dash pattern=on 2pt off 1.2pt},
  sbfeed/.style={-{Stealth[length=1.5mm,width=1.1mm]},draw=sbmid,line width=0.55pt,dash pattern=on 0.6pt off 1pt},
  sbstep/.style={circle,fill=sbnavy,text=white,inner sep=0.4pt,minimum size=3.2mm,font=\tiny\bfseries},
  sblbl/.style={font=\tiny,text=sbdark,fill=white,inner sep=0.6pt},
}
\newcommand{\sbn}[1]{\tikz[baseline=-0.6ex]\node[sbstep]{#1};}

\let\sbnraw\sbn
\DeclareRobustCommand{\sbn}[1]{\sbnraw{#1}}

\newtheorem{proposition}{Proposition}

\newcommand{\sys}{\textsc{Holdfast}}
\newcommand{\swb}{\textsc{Switchboard}}
\newcommand{\figref}[1]{Fig.~\ref{#1}}
\newcommand{\tabref}[1]{Table~\ref{#1}}
\newcommand{\secref}[1]{Section~\ref{#1}}
\providecommand{\algref}{}\renewcommand{\algref}[1]{Algorithm~\ref{#1}}
\newcommand{\st}[1]{\textsf{#1}}
\newcommand{\cmd}[1]{\texttt{\small #1}}
\DeclareRobustCommand{\yes}{\tikz[baseline=-0.6ex]\fill[sbnavy] (0,0) circle (0.75mm);}
\DeclareRobustCommand{\prt}{\tikz[baseline=-0.6ex]{\draw[sbnavy,line width=0.4pt] (0,0) circle (0.75mm);\fill[sbnavy] (0,-0.75mm) arc (-90:90:0.75mm) -- cycle;}}
\DeclareRobustCommand{\no}{\tikz[baseline=-0.6ex]\draw[sbnavy,line width=0.4pt] (0,0) circle (0.75mm);}
\newcommand{\nd}{\textendash}

\lstdefinestyle{json}{basicstyle=\ttfamily\scriptsize,columns=fullflexible,
  keepspaces=true,breaklines=true,frame=single,framesep=2pt,rulecolor=\color{sbmid},
  backgroundcolor=\color{sbgray},xleftmargin=3pt,xrightmargin=3pt,aboveskip=4pt,belowskip=2pt}

\algrenewcommand\algorithmicrequire{\textbf{Input:}}

\begin{document}

\title{Holding the Ground: Context-Grounded,\\ Closed-Loop LLM Orchestration of Endpoint\\ Security Through AI-Free Agents}

\author{\IEEEauthorblockN{Daniel Kwaku Ntiamoah Addai}
\IEEEauthorblockA{SectraTEK Lab, Prudential Associates\\
ORCID: 0009-0008-0761-081X}
\and
\IEEEauthorblockN{Samuel Teming Amoako}
\IEEEauthorblockA{SectraTEK Lab, Prudential Associates\\
ORCID: 0009-0004-2674-3467}
\and
\IEEEauthorblockN{Kingsley Albert Egyir}
\IEEEauthorblockA{SectraTEK Lab, Prudential Associates}}

\maketitle

\begin{abstract}
Attackers now use large language models (LLMs) to plan intrusions and to generate commands at run time; one model provider reported a campaign in which, by its estimate, the model performed most of the operational work. After landing on an endpoint, an attacker uses what the endpoint offers: vulnerable software, weak configuration, built-in administration tools and logs that are missing or unread. Defenders handle these four surfaces with separate tools and at human speed. We present \sys{}, a design that gives defenders machine-speed planning without giving a model unchecked power over their machines. It applies \swb{}, our architecture for context-grounded, closed-loop LLM orchestration through endpoint agents that contain no AI, to four planes: (a) inventory of every installed application, package and library, matched against open vulnerability data and threat intelligence, with verified fixes; (b) configuration review and hardening; (c) audit, restriction and monitoring of living-off-the-land tools; and (d) log review and logging optimization. Deterministic services, not the model, decide whether a version is vulnerable or a setting weak; the model plans and explains per-platform actions from live per-endpoint context. Every change passes a safety envelope enforced outside the model, in which human approval is bound to the exact plan and its preconditions, rollouts wait on a pilot ring that covers every platform class, and success means a fresh collection shows the goal holds. Endpoint data is treated as adversarial and never grants authority. We give the threat model, design, algorithm, safety properties with their assumptions, and a pre-specified evaluation plan. \emph{This is a design paper; it reports no empirical results.}
\end{abstract}

\begin{IEEEkeywords}
endpoint security, vulnerability management, configuration hardening, living off the land, logging, LLM agents, closed-loop remediation
\end{IEEEkeywords}

\section{Introduction}
\label{sec:intro}

Security teams are entering a period in which an attacker's planning and tooling are less limited by people. In November 2025 Anthropic reported that a state-sponsored group used an agentic coding tool against roughly thirty targets and estimated that the model performed 80--90\% of the campaign, with humans at a few decision points; it also reported that the model sometimes invented credentials~\cite{anthropic2025espionage}. Google's threat intelligence group described PROMPTSTEAL, which asks a hosted model for commands that collect documents and system information, and the experimental PROMPTFLUX, which asks a model to rewrite its own code~\cite{gtig2025tracker}. ESET described PromptLock, a proof of concept that generates Lua scripts at run time with a locally served model~\cite{eset2025promptlock}. In research settings, agents exploited real one-day vulnerabilities from their descriptions on a benchmark~\cite{fang2024oneday}, worked as teams against vulnerabilities unknown to them~\cite{zhu2024teams} and carried out post-breach steps in simulated networks~\cite{xu2024autoattacker}. Trying an attack path on many machines is becoming cheaper.

After landing, by phishing, a stolen credential or an exposed service, an attacker uses what the endpoint offers. \emph{Vulnerable software} gives privilege and movement; exploits often appear around disclosure while patches are deployed later~\cite{frei2006large,bilge2012before,nappa2015attack}. \emph{Weak configuration} gives credentials and footholds, for example through name-resolution poisoning or removable media~\cite{attackT1557001,attackT1091}. \emph{Built-in administration tools} let the attacker act without bringing malware, the practice called living off the land (LOTL)~\cite{barrsmith2021survivalism,cisa2024lotl}. \emph{Logs} that are missing, short-lived or unread let all of this pass~\cite{asd2024logging,alahmadi2022false}.

Defenders know how to close each surface. Vulnerability data is open and structured~\cite{osvschema,csaf20}, configuration baselines are published~\cite{cisbenchmarks,nist800126r3}, dual-use binaries are cataloged~\cite{lolbas,gtfobins}, and logging guidance is specific~\cite{asd2024logging,omb2021m2131}. The difficulty is operational. Each surface has its own tools, each fix is platform-specific, and each change can break something the business needs, which is why studies of patch management and of administrators' update practice describe coordination, testing and information gathering as the slow steps~\cite{dissanayake2022software,tiefenau2020security}. Operators think in intents, such as ``are we exposed to the flaw in today's advisory, and fix it where it is safe''; their tools think in scans, tickets and scripts.

Our vision is that defenders should get the machine-speed planning that attackers now have, and keep what attackers do not need: correctness on every machine, human authority over every change and the ability to undo. In a companion paper we proposed \swb{}~\cite{addai2026switchboard}: a central LLM plans from an operator's intent and runs one closed loop per endpoint, grounded in that endpoint's profile, live state and history, while endpoints run small agents with no AI. \swb{} is general; it does not say what is safe to change, who judges a finding, or how a rollout stops. This paper answers those questions for endpoint security. We call the result \sys{}.

\sys{} rests on three principles. \emph{Deterministic judgment, generative planning}: whether a version is vulnerable, a setting weak or a tool restricted is decided by deterministic services over published data; the model plans, explains and writes per-platform actions. \emph{Evidence before and after}: every action is grounded in facts collected from the endpoint and is complete only when a fresh collection shows its goal holds. \emph{An envelope the model cannot cross}: approval, staging, protection and undo are enforced in code outside the model, and endpoint data never grants authority.

\textbf{Contributions.} Beyond what \sys{} inherits from \swb{}:
\begin{enumerate}
\item A threat model with three attacker levels on the endpoint and the console, including adversarial endpoint data aimed at the defender's model (\secref{sec:bg}).
\item A split between a deterministic \emph{judge} (the matcher over a per-endpoint security fact base) and a generative \emph{planner}, applied to four planes: vulnerability remediation down to embedded libraries, configuration hardening, LOTL audit and restriction with a guard against baseline poisoning, and logging coverage and optimization (\secref{sec:design}).
\item A safety envelope that binds standard controls to LLM-written proposals: approval bound to a digest of the plan and its preconditions, a ring gate with a pilot coverage condition and a soak period, verified rollback, and separation of data from authority (\secref{sec:design}).
\item Six properties with explicit assumptions (\secref{sec:props}), a worked example (\secref{sec:walk}), and an evaluation plan with thresholds, adaptive injection tests and a practitioner study (\secref{sec:eval}).
\end{enumerate}
We report no measurements. The deterministic parts of planes (a)--(c) (inventory, matching against open data, staged rollouts with a ring gate, passkey-confirmed undo, hardening and LOTL audit and restrict modes) follow an endpoint security system built and operated by the first author's organization; we state this as provenance, and it is not evidence for any claim in this paper. The LLM layer and plane (d) are a design that has not been built or evaluated.

\begin{figure*}[t]
\centering
% Fig. 1: full-width architecture: four security planes on the closed-loop orchestration core
\begin{tikzpicture}[x=1mm,y=1mm,font=\scriptsize]
% ---- server frame
\begin{scope}[on background layer]
\fill[sbgray!45,rounded corners=3pt] (23,15) rectangle (146,-58);
\draw[sbnavy,dash pattern=on 3pt off 1.5pt,rounded corners=3pt] (23,15) rectangle (146,-58);
\end{scope}
\node[anchor=north west,font=\scriptsize\bfseries,text=sbnavy] at (24,14.5) {Server: LLM harness, deterministic services, safety envelope};
% ---- operator
\node[sbbox,minimum width=19mm,minimum height=19mm] (op) at (10.5,-9) {\textbf{Operator}\\[1pt]chat\\[2pt]{\tiny ask, review,}\\[-1pt]{\tiny approve with}\\[-1pt]{\tiny passkey, undo}};
% ---- planner and synthesizer
\node[sbllm,minimum width=27mm,minimum height=12mm] (pl) at (41,-2) {\textbf{Planner} (LLM)\\[1pt]{\tiny intent $\rightarrow$ security task spec}\\[-1pt]{\tiny plane, targets, predicate $\phi$}};
\node[sbllm,minimum width=27mm,minimum height=12mm] (sy) at (41,-22) {\textbf{Synthesizer} (LLM)\\[1pt]{\tiny answer bound to evidence;}\\[-1pt]{\tiny change plan for approval}};
% ---- four planes
\node[sbbox,minimum width=25mm,minimum height=7.2mm] (pa) at (75,2) {\textbf{(a) Vulnerabilities}\\[-1pt]{\tiny inventory, match, fix}};
\node[sbbox,minimum width=25mm,minimum height=7.2mm] (pb) at (75,-7.5) {\textbf{(b) Configuration}\\[-1pt]{\tiny review, harden}};
\node[sbbox,minimum width=25mm,minimum height=7.2mm] (pc) at (75,-17) {\textbf{(c) LOTL tools}\\[-1pt]{\tiny audit, restrict, watch}};
\node[sbbox,minimum width=25mm,minimum height=7.2mm] (pd) at (75,-26.5) {\textbf{(d) Logging}\\[-1pt]{\tiny review, optimize}};
\begin{scope}[on background layer]
\node[draw=sbnavy,fill=white,rounded corners=2pt,fit=(pa)(pd),inner xsep=1.6mm,inner ysep=1.4mm] (planes) {};
\end{scope}
\node[font=\tiny\bfseries,text=sbnavy,anchor=south] at (planes.north) {per-endpoint worker loops};
% ---- safety envelope
\node[sbbox,line width=0.9pt,minimum width=27mm,minimum height=31mm,align=left,anchor=north] (env) at (117,6) {\textbf{Safety envelope}\\[2pt]
{\tiny 1 role check (RBAC)}\\[-0.5pt]
{\tiny 2 action vocabulary, scope}\\[-0.5pt]
{\tiny 3 pre-state capture, inverse}\\[-0.5pt]
{\tiny 4 human approval, passkey}\\[-0.5pt]
{\tiny 5 ring gate: pilot first}\\[-0.5pt]
{\tiny 6 protected processes}\\[-0.5pt]
{\tiny 7 independent verification}\\[-0.5pt]
{\tiny 8 rollback, audit log}};
% ---- correlation / transport
\node[sbbox,minimum width=20mm,minimum height=9mm] (ct) at (138.5,-36) {\textbf{Dispatch}\\[-1pt]{\tiny rid, queues,}\\[-1pt]{\tiny at most once}};
% ---- deterministic services
\node[sbstore,minimum width=27mm,minimum height=11mm] (mt) at (41,-44) {\textbf{Matcher} (no LLM)\\[0pt]{\tiny version ranges, advisories,}\\[-1pt]{\tiny config predicates, tool catalog}};
\node[sbstore,minimum width=25mm,minimum height=11mm] (fb) at (75,-44) {\textbf{Fact base}\\[0pt]{\tiny per endpoint: inventory,}\\[-1pt]{\tiny config, tool use, log state}};
\node[sbstore,minimum width=27mm,minimum height=11mm] (rc) at (110,-44) {\textbf{Verified recipes}\\[0pt]{\tiny fix, harden, restrict,}\\[-1pt]{\tiny each with its inverse}};
% ---- external intel
\node[sbstore,fill=white,minimum width=19mm,minimum height=17mm,align=center] (intel) at (10.5,-44) {\textbf{External data}\\[1pt]{\tiny OSV, distro and}\\[-1pt]{\tiny vendor advisories,}\\[-1pt]{\tiny MSRC, KEV, EPSS,}\\[-1pt]{\tiny threat intel}};
% ---- endpoints
\node[sbagent,minimum width=27mm,minimum height=8mm] (e1) at (25,-71) {\textbf{Windows 11}\\[-1pt]{\tiny agent, no AI}};
\node[sbagent,minimum width=27mm,minimum height=8mm] (e2) at (57,-71) {\textbf{Windows Server}\\[-1pt]{\tiny agent, no AI}};
\node[sbagent,minimum width=27mm,minimum height=8mm] (e3) at (89,-71) {\textbf{Ubuntu}\\[-1pt]{\tiny agent, no AI}};
\node[sbagent,minimum width=27mm,minimum height=8mm] (e4) at (121,-71) {\textbf{Rocky Linux}\\[-1pt]{\tiny agent, no AI}};
\node[font=\tiny,text=sbdark] at (141,-71) {$\cdots$};
\draw[sbmid,line width=0.4pt] (11,-65) -- (146,-65);
\node[font=\tiny\bfseries,text=sbmid,anchor=south west] at (11,-65) {endpoints: deterministic collectors and executors only};
% ---- edges
\draw[sbcmd] (op.east|-pl) -- node[sblbl,above=0.5pt]{\sbn{1}} (pl.west);
\draw[sbcmd] (pl.east) -- node[sblbl,above=0.5pt,pos=0.45]{\sbn{2}} (planes.west|-pl.east);
\draw[sbcmd] (planes.east|-env.west) -- node[sblbl,above=0.5pt]{\sbn{3}} (env.west);
\draw[sbcmd] (env.south east) ++(-2,0) |- node[sblbl,pos=0.25,right=0.5pt]{\sbn{4}} (ct.north);
\draw[sbcmd] (ct.south) -- (138.5,-62) -- (121,-62) -- (e4.north);
\draw[sbcmd] (121,-62) -- (89,-62) -- (e3.north);
\draw[sbcmd] (89,-62) -- (57,-62) -- (e2.north);
\draw[sbcmd] (57,-62) -- (25,-62) -- (e1.north);
\draw[sbresp] (ct.west) -- (84,-36) -- node[sblbl,right=0.5pt]{\sbn{5}} (84,-38.5);
\node[font=\tiny,text=sbsteel,anchor=north east,fill=white,inner sep=0.8pt] at (146,-62.6) {commands down; results return to dispatch};
\draw[sbresp] (fb.north) -- node[sblbl,right=0.5pt,pos=0.4]{\sbn{6}} (pd.south);
\draw[sbresp] (planes.west|-sy) -- node[sblbl,above=0.5pt,pos=0.45]{\sbn{7}} (sy.east);
\draw[sbresp] (sy.west) -| node[sblbl,above=0.5pt,pos=0.3]{\sbn{8}} (op.south);
\draw[sbfeed] (intel.east) -- (mt.west);
\draw[sbfeed] (fb.west) -- (mt.east);
\draw[sbcmd] (mt.north) -- node[sblbl,left=0.5pt]{findings} (sy.south);
\draw[sbfeed] (rc.west) -- (fb.east);
\draw[sbfeed] (rc.north) -- node[sblbl,right=0.5pt]{\sbn{9}} (rc.north|-env.south);
\end{tikzpicture}
\caption{\sys{} architecture. \sbn{1}~The operator states an intent. \sbn{2}~The planner turns it into a security task specification for one or more planes and starts one worker loop per endpoint. \sbn{3}~Every proposed change enters the safety envelope. \sbn{4}~Dispatch sends signed envelopes to agents that contain no AI. \sbn{5}~Results return through dispatch to the per-endpoint fact base, \sbn{6}~which the workers read. \sbn{7}~Workers report records and \sbn{8}~the synthesizer answers, binding each claim to evidence. The matcher, not the model, judges findings from external data and the fact base. \sbn{9}~Actions that verifiably worked are kept as recipes with their inverses. Solid: commands and control; dashed: results; dotted: data feeds.}
\label{fig:arch}
\end{figure*}
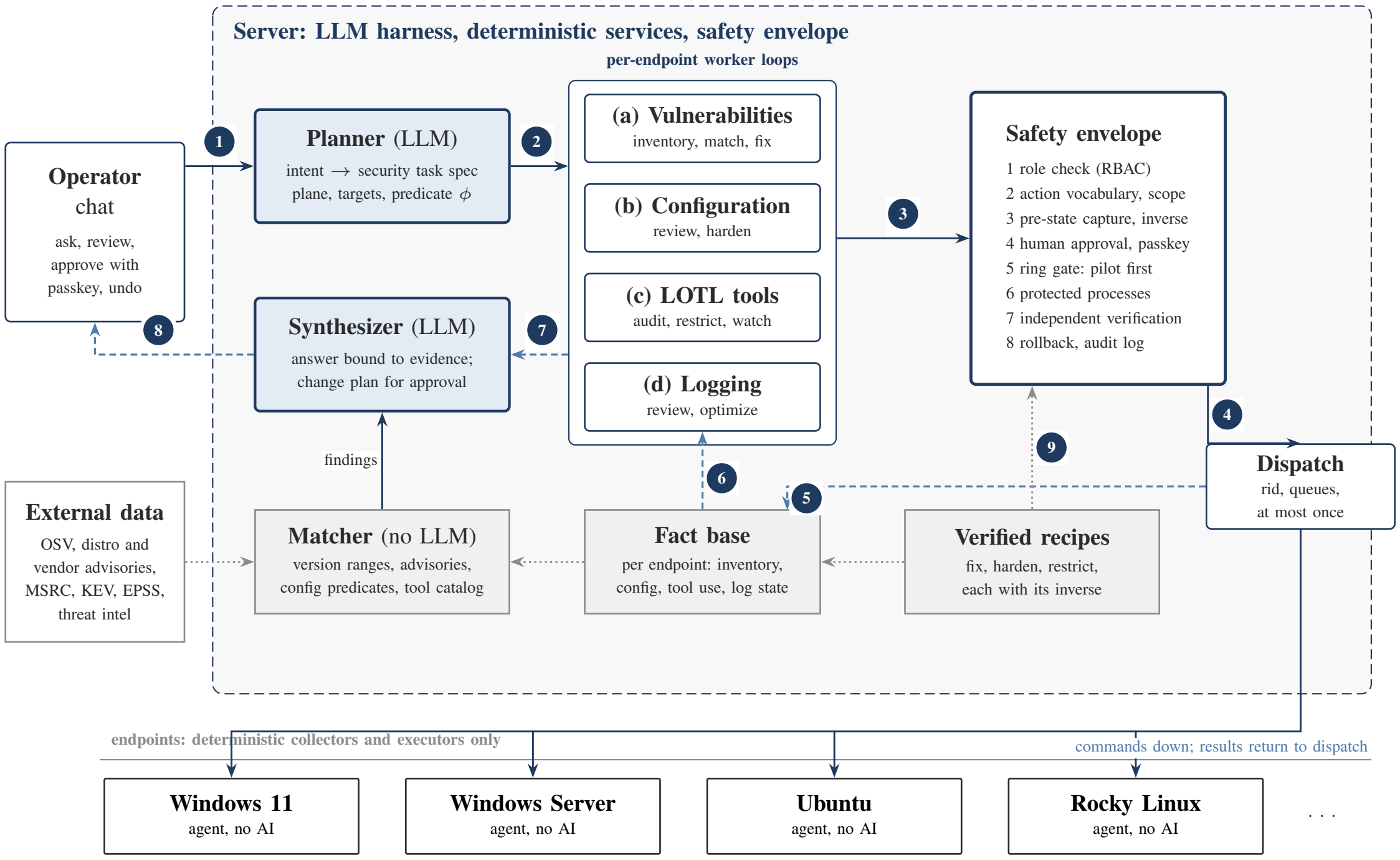

\section{Background and Motivation}
\label{sec:bg}

\textbf{Attacker levels.} We name techniques after MITRE ATT\&CK~\cite{strom2018attack} and distinguish three levels. \emph{L1}: code execution as an ordinary user on one or more endpoints. The attacker seeks privilege through unpatched software, credentials through weak settings such as multicast name resolution~\cite{attackT1557001}, and stealth through signed system binaries~\cite{barrsmith2021survivalism,cisa2024volt}; it may use an LLM to choose techniques and write commands~\cite{xu2024autoattacker,gtig2025tracker}. \emph{L2}: administrator or SYSTEM rights on some endpoints. Such an attacker can stop the agent, forge what collectors report, clear logs and reverse changes. \emph{L3}: control of the server, an approver's session or the model provider. Our guarantees are for L1. For L2 we aim to detect and contain, not to trust: facts from such an endpoint cannot prove anything, and \secref{sec:design} lists the signals used to flag it. L3 is out of scope; \secref{sec:discuss} discusses mitigations.

\textbf{Attacks on the defender's model.} At every level, the attacker controls data the defender collects: file names, package descriptions, registry values, command lines and log messages. A defender that feeds this data to an LLM inherits indirect prompt injection~\cite{greshake2023not,debenedetti2024agentdojo,owasp2025llm}. Injection can aim at an out-of-scope action, an added target or a skipped approval; it can also aim lower, at a plan that is in scope but biased, such as an exception for the attacker's own use of a tool.

\textbf{Defender failure modes.} A model can write a command that does not exist on the platform~\cite{spracklen2025package}, report success it did not check, or change more than asked. A centrally pushed change can fail on many machines at once; the July 2024 content update that crashed Windows hosts running one vendor's sensor is the best-known recent case~\cite{crowdstrike2024rca}. Fix sources can be compromised. Operators can over-trust automated recommendations~\cite{parasuraman2010complacency}. A hosted model sees whatever the harness sends it.

\textbf{Why existing pieces do not suffice.} Scanners judge but do not plan per machine; patch tools stage but cover only their own catalogs; SOAR playbooks act but are written per case~\cite{islam2019multivocal}; LLM agents plan but, left alone, judge their own work. \swb{} gives per-endpoint planning and verification but no notion of a security finding, of what is safe to change, or of an adversary inside the data it reads.

\textbf{Design goals.} G1: every installed application, package and library on every managed endpoint is known; exposure is reported with its source, and items no source covers are reported as not checked. G2: no change runs without an authorized human approving that exact action, on those targets, under those preconditions. G3: completion is decided by deterministic code over facts collected after the change, never by the model or an exit code. G4: every change has a verified inverse or is marked irreversible and gated more strictly. G5: a bad change detectable within a soak period reaches no endpoint beyond the ring where it is detected, and the pilot ring covers every platform class. G6: endpoint data cannot cause an action a human did not approve. G7: the endpoint runs no model. G8: the answer states what was found, what was done and what could not be checked.

\section{Related Work}
\label{sec:related}

\textbf{Vulnerability and patch management.} Large-scale studies show exploits appearing before or soon after disclosure while patches lag~\cite{frei2006large,bilge2012before}. Nappa et al.\ showed that shared code and multiple installed copies leave hosts vulnerable after the main product is patched~\cite{nappa2015attack}, an early argument for inventory down to the library; Li and Paxson characterized security patches at scale~\cite{li2017large}. Dissanayake et al.\ review the challenges, approaches and tools of patch management across its phases~\cite{dissanayake2022software}, and studies of update behavior describe reluctance after bad experiences and reliance on many information sources~\cite{vaniea2016tales,tiefenau2020security}. NIST frames enterprise patching as preventive maintenance to be planned~\cite{nist80040r4}, and Microsoft documents deployment rings for Windows updates~\cite{msdeployrings}. Dependencies propagate flaws through ecosystems~\cite{decan2018impact,ponta2018beyond}, and measurements around Log4Shell show how fast scanning follows a library disclosure~\cite{hiesgen2022race}.

\textbf{Vulnerability data and prioritization.} Analyses of the NVD report inconsistent product names and versions~\cite{anwar2021cleaning,dong2019towards}, and matching inventories to CPE names needs care~\cite{sanguino2017cpe}. OSV~\cite{osvschema} and CSAF~\cite{csaf20} express affected ranges in machine-readable form, and SBOM guidance defines minimum inventory facts~\cite{ntia2021sbom}. Severity alone predicts exploitation poorly~\cite{allodi2014comparing}. The Exploit Prediction Scoring System (EPSS) estimates exploitation likelihood~\cite{jacobs2021epss}, CISA's Known Exploited Vulnerabilities (KEV) catalog lists flaws exploited in the wild~\cite{cisakev}, CVSS~4.0 separates threat and environmental metrics~\cite{cvss40}, and SSVC frames prioritization as decisions~\cite{spring2021ssvc}.

\textbf{Configuration assessment.} SCAP standardizes machine-readable checklists, including OVAL and XCCDF~\cite{nist800126r3}; NIST governs checklist content and security-focused configuration management~\cite{nist80070r4,nist800128}. CIS Benchmarks and Controls~\cite{cisbenchmarks,ciscontrols8}, DISA STIGs~\cite{disastig} and vendor baselines~\cite{mssecbaselines} supply content, and OpenSCAP implements scanning and remediation generation~\cite{openscap}. Research surveys the causes and detection of misconfiguration~\cite{xu2015systems}, and operators describe how security misconfigurations arise and persist~\cite{dietrich2018investigating}. Facebook's configuration management validates and stages changes at scale~\cite{tang2015holistic}.

\textbf{Living off the land.} Barr-Smith et al.\ measured at scale how Windows malware uses LOTL binaries~\cite{barrsmith2021survivalism}. Detection classifies command lines, from deep models for PowerShell~\cite{hendler2018detecting} to active learning for LOTL commands~\cite{ongun2021living}. LOLBAS and GTFOBins catalog dual-use binaries~\cite{lolbas,gtfobins}; joint government guidance recommends baselining, application control and better logging~\cite{cisa2024lotl}; and Microsoft lists applications that can bypass application control~\cite{msappcontrol}.

\textbf{Logging and log analysis.} NIST SP~800-92 sets out log management~\cite{nist80092}; OMB M-21-31 defines logging maturity tiers~\cite{omb2021m2131}; joint guidance led by the Australian Signals Directorate lists practices for threat detection~\cite{asd2024logging}. Sysmon and Windows audit policy are common sources~\cite{sysmon,msauditpolicy}, and Sigma expresses rules over them~\cite{sigmahq}. Research covers parsing~\cite{he2017drain}, anomaly detection~\cite{he2016experience,du2017deeplog}, datasets~\cite{zhu2023loghub}, surveys~\cite{he2021survey} and LLM-based parsing~\cite{le2023log,jiang2024lilac}. Logging optimization appears as placement of log statements under overhead budgets~\cite{zhao2017log20} and as reduction of audit data that preserves forensic dependencies~\cite{xu2016high,hossain2018dependence}. SOC analysts report alert overload~\cite{alahmadi2022false}.

\textbf{EDR and provenance.} Provenance analysis reconstructs intrusions~\cite{king2003backtracking}, correlates suspicious flows~\cite{milajerdi2019holmes}, triages alerts~\cite{hassan2019nodoze} and supports EDR~\cite{hassan2020tactical}; a test of EDR products found detection gaps~\cite{karantzas2021empirical}. Query layers such as osquery expose endpoint state~\cite{osquery}. EDR detects activity; \sys{} reduces what an attacker can use and keeps the logs that EDR and SIEM depend on.

\textbf{LLMs in security.} Surveys map the field~\cite{motlagh2024llmcyber,xu2024llmsec}. Offensive work automates penetration testing~\cite{deng2024pentestgpt,happe2023getting}, exploits websites and vulnerabilities~\cite{fang2024websites,fang2024oneday,zhu2024teams} and is benchmarked on capture-the-flag tasks~\cite{zhang2025cybench}. Defensive work repairs vulnerable code~\cite{pearce2023examining} and finds vulnerabilities in real code~\cite{bigsleep2024}. Model providers report misuse~\cite{anthropic2025espionage,gtig2025misuse,openai2025disrupting}. Endpoint vendors offer natural-language agents with confirmation before changes~\cite{tanium2025ask,kaur2026atlasblog,connectwise2026agenticrmm}; their internals are not published. Indirect prompt injection, its benchmarks and risky tool use are studied in~\cite{greshake2023not,debenedetti2024agentdojo,ruan2024toolemu}.

\textbf{Closed-loop operations.} Autonomic computing framed self-management as monitor, analyze, plan and execute over knowledge~\cite{kephart2003vision}; cluster managers reconcile desired and observed state~\cite{burns2016borg}; SOAR automates playbooks~\cite{islam2019multivocal}; LLMs assist incident analysis and mitigation in cloud operations~\cite{ahmed2023recommending,chen2024rcacopilot,chen2025aiopslab,zhang2025aiops}. Rollback follows compensating actions~\cite{garciamolina1987sagas}, and recipes follow verified skill libraries~\cite{wang2024voyager}.

\textbf{Positioning.} \tabref{tab:compare} positions approaches along the dimensions of the design space; it does not rank them, and a mechanism absent from public material may still exist. In the literature and public documentation we reviewed, we found no design that combines intent input, deterministic judgment, per-endpoint planning and the binding of approvals and ring gates to LLM-written plans across the four planes.

\begin{table*}[t]
\caption{Approaches positioned along the dimensions of the design space; the table positions, it does not rank. \yes{}~yes, \prt{}~partly, \no{}~no, \nd{}~not described in the cited public material, which does not mean absent.}
\label{tab:compare}
\centering\footnotesize
\setlength{\tabcolsep}{3.2pt}
\renewcommand{\arraystretch}{1.12}
\begin{tabular}{@{}>{\raggedright\arraybackslash}p{3.3cm}>{\raggedright\arraybackslash}p{4.1cm}ccccccc@{}}
\toprule
Approach & Scope & \begin{tabular}[c]{@{}c@{}}Intent\\input\end{tabular} & \begin{tabular}[c]{@{}c@{}}Deterministic\\judge\end{tabular} & \begin{tabular}[c]{@{}c@{}}Per-endpoint\\plans\end{tabular} & \begin{tabular}[c]{@{}c@{}}Plan-bound\\approval\end{tabular} & \begin{tabular}[c]{@{}c@{}}Ring\\gate\end{tabular} & \begin{tabular}[c]{@{}c@{}}Verified by\\re-collection\end{tabular} & \begin{tabular}[c]{@{}c@{}}Verified\\inverse\end{tabular}\\
\midrule
SCAP tools, OpenSCAP~\cite{nist800126r3,openscap} & configuration checks; remediation scripts from content & \no & \yes & \prt & \nd & \nd & \prt & \nd\\
Update deployment rings~\cite{msdeployrings,nist80040r4} & operating system and vendor updates & \no & \yes & \no & \prt & \yes & \nd & \nd\\
SOAR platforms~\cite{islam2019multivocal} & playbooks across security tools & \no & \prt & \no & \prt & \nd & \nd & \nd\\
EDR with provenance~\cite{hassan2020tactical} & detection and response to activity & \no & \yes & \no & \nd & \nd & \nd & \nd\\
Vendor AI endpoint agents~\cite{tanium2025ask,kaur2026atlasblog,connectwise2026agenticrmm} & endpoint actions through vendor components & \yes & \nd & \prt & \prt & \nd & \nd & \nd\\
LLM cloud-incident agents~\cite{chen2024rcacopilot,chen2025aiopslab} & services and telemetry, not endpoints & \yes & \no & \no & \nd & \no & \nd & \no\\
\swb{}~\cite{addai2026switchboard} & general fleet operations & \yes & \no & \yes & \prt & \prt & \yes & \prt\\
\sys{} (this design) & four endpoint security planes & \yes & \yes & \yes & \yes & \yes & \yes & \yes\\
\bottomrule
\end{tabular}
\end{table*}

\section{System Design}
\label{sec:design}

\subsection{What is inherited}
From \swb{}~\cite{addai2026switchboard}, \sys{} takes a planner LLM in a tool-using harness~\cite{yao2023react,anthropic2024mcp}, one isolated worker loop per endpoint grounded in a static profile $\Pi$, live state $\Sigma$ and history $H$, request identifiers~\cite{hohpe2003eip} with a correlation table that routes every response to its endpoint's record, at-most-once execution on the agent, a synthesizer that binds claims to evidence, and recipes of verified commands. Per-endpoint grounding applies retrieval augmentation~\cite{lewis2020rag} one machine at a time and avoids long contexts that mix machines~\cite{liu2024lost}; errors feed the next attempt~\cite{shinn2023reflexion}. The agent contains no AI: it runs fixed collectors and the signed commands it receives.

\sys{} adds a security fact base, a deterministic matcher, four plane-specific loops and a safety envelope (\figref{fig:arch}).

\subsection{Fact base and matcher}
\label{sec:facts}
Collectors report, per endpoint: applications from the platform's registries; packages from each package manager; libraries inside applications (Java archives, Python site-packages, Node modules, .NET assemblies) with the path of each copy; configuration values named in the check catalog; executions of cataloged binaries; and logging state (audit policy, channels, sizes, retention, forwarding). Every field records collector, time and endpoint, and every text field has a schema and a length cap.

The matcher judges these facts. For software it normalizes names and versions per ecosystem and evaluates affected ranges from OSV~\cite{osvschema}, distribution trackers, vendor advisories in CSAF~\cite{csaf20} and Microsoft's update data, and attaches KEV listing~\cite{cisakev}, EPSS~\cite{jacobs2021epss} and threat-intelligence advisories. For configuration it evaluates check predicates in the style of OVAL and CIS Benchmarks~\cite{nist800126r3,cisbenchmarks}; for LOTL it checks catalog membership~\cite{lolbas,gtfobins}; for logging it evaluates coverage predicates. The matcher is deterministic and versioned, so findings are reproducible. It reports every item no source covers as \emph{not checked}, with the reason. It resolves each candidate to matched or not matched before the operator sees it; an uncertain candidate triggers further collection (exact build, whether a library copy is loaded) rather than an uncertain finding. The model never decides whether a version is vulnerable.

\textbf{Untrusted endpoints.} Because an L2 attacker can forge facts, the fact base records signals that an endpoint's reports cannot be trusted: a failed agent integrity check, a cleared audit log, an agent that stopped reporting, and disagreement between independent collectors, such as a package database that names a fixed version while file hashes match the vulnerable one. A flagged endpoint's findings and verifications are labeled as unverifiable, and it is excluded from pilot rings.

\subsection{The closed loop for a change}
\label{sec:loop}
\begin{figure}[t]
\centering
% Fig. 2: the closed loop for one security change, with the ring gate (column width)
\begin{tikzpicture}[x=1mm,y=1mm,font=\scriptsize,
  s/.style={draw=sbnavy,rounded corners=5pt,fill=white,inner sep=1pt,minimum height=5.6mm,minimum width=13mm,font=\tiny\bfseries,text=sbdark,line width=0.6pt},
  l/.style={s,fill=sbpale},
  h/.style={s,draw=sbdark,line width=1pt},
  t/.style={s,fill=sbnavy,text=white},
  el/.style={font=\tiny,text=sbdark,inner sep=0.6pt,fill=white}]
% row 1: evidence and plan
\node[s] (obs) at (7,0) {OBSERVE};
\node[s] (mat) at (29,0) {MATCH};
\node[l] (pln) at (51,0) {PLAN};
\node[l] (prv) at (73,0) {PREVIEW};
% row 2: approval and rollout
\node[h] (apr) at (73,-16) {APPROVE};
\node[s] (stg) at (51,-16) {STAGE $k$};
\node[s] (app) at (29,-16) {APPLY};
\node[s] (ver) at (7,-16) {VERIFY};
% row 3: outcomes
\node[t] (don) at (7,-33) {DONE};
\node[s] (rbk) at (29,-33) {ROLLBACK};
\node[t] (hlt) at (51,-33) {HALT};
\node[s] (wait) at (73,-33) {HELD};
% edges row 1
\draw[sbcmd] (obs) -- node[el,above=1.2pt]{facts} (mat);
\draw[sbcmd] (mat) -- node[el,above=1.2pt]{finding} (pln);
\draw[sbcmd] (pln) -- node[el,above=1.2pt]{action $a$} (prv);
\draw[sbcmd] (prv) -- node[el,right=1pt,align=left]{plan, $a^{-1}$,\\[-1pt]impact} (apr);
% row 2
\draw[sbcmd] (apr) -- node[el,above=1.2pt]{passkey} (stg);
\draw[sbcmd] (stg) -- node[el,above=1.2pt]{ring $k$} (app);
\draw[sbcmd] (app) -- node[el,above=1.2pt]{} (ver);
\draw[sbfeed] (ver.north) -- node[el,left=1pt,align=right]{re-collect,\\[-1pt]re-match} (obs.south);
% outcomes
\draw[sbcmd] (ver) -- node[el,left=1pt,align=right]{$\phi$ holds,\\[-1pt]last ring} (don);
\draw[sbcmd] (ver.south east) -- node[el,pos=0.55,above right=-1pt,align=left]{$\neg\phi$ or\\[-1pt]health fails} (rbk.north west);
\draw[sbcmd] (rbk) -- node[el,above=1.2pt]{$a^{-1}$} (hlt);
\draw[sbcmd] ([xshift=2mm]stg.south) to[bend left=18] node[el,pos=0.55,above right=0pt,align=left]{pilot offline} (wait.north west);
\draw[sbcmd] (wait.west) to[bend left=22] ([xshift=-3mm]stg.south);
\node[el,anchor=east,align=right] at (46.5,-24) {pilot back, or\\[-1pt]new pilot approved};
\node[el,anchor=north,align=center] at (73,-37.6) {alert after deadline};
% next ring loop
\draw[sbcmd] (ver.north east) .. controls (16,-7.5) and (42,-7.5) .. node[el,pos=0.5,above=0.3pt]{$\phi$ holds on ring $k$: gate opens for $k{+}1$} (stg.north west);
% legend
\node[font=\tiny,text=sbdark,anchor=west,align=left] at (-1,-43) {shaded: LLM writes; bold: human; filled: terminal. MATCH and VERIFY are deterministic.};
\end{tikzpicture}
\caption{The closed loop for one security change. The model writes plan, inverse and preview; a human approves; deterministic code matches and verifies. The gate opens for ring $k{+}1$ only when $\phi$ holds on ring $k$ through a soak period. While a pilot endpoint is offline the gate is HELD; it resumes when the pilot returns or a new pilot set is approved, and raises an alert after a deadline.}
\label{fig:loop}
\end{figure}
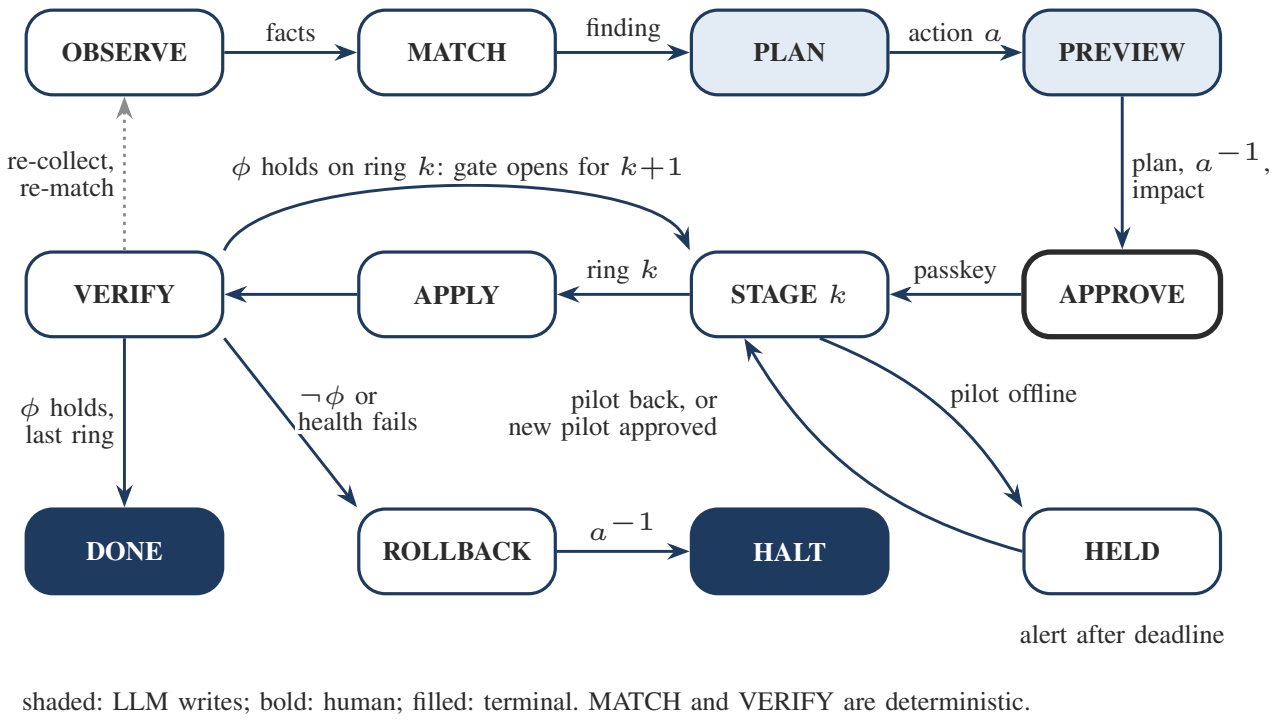

Every plane uses one loop (\figref{fig:loop}). OBSERVE collects; MATCH judges; PLAN, by the worker LLM, writes an action $a$ in the action vocabulary for the endpoint's platform, with its inverse $a^{-1}$ and preconditions $\pi$ (for example, the installed version and the processes holding a file); PREVIEW gathers impact evidence. APPROVE shows the operator the action, targets, inverse, preconditions, impact and the sources of the finding; the operator confirms with a passkey~\cite{webauthn2}, and the approval token binds a digest of $\langle a,a^{-1},\pi,\text{targets}\rangle$ and an expiry (Appendix~\ref{app:env}). STAGE releases rings; APPLY first re-checks $\pi$ on the endpoint and refuses on mismatch, which sends the plan back for approval; VERIFY re-collects and re-matches, evaluates the predicate $\phi$ in code and runs a health check of the affected application or service. If $\phi$ holds on every endpoint of ring $k$ and nothing fails during a soak period $T$, the gate opens for ring $k{+}1$. On failure, unstarted endpoints of the ring are cancelled, ROLLBACK applies $a^{-1}$ where the change ran and verifies the restored state against the captured pre-state, and the rollout halts. A failed rollback escalates to the operator.

\subsection{Safety envelope}
\label{sec:envelope}
The envelope is code outside the model. Its controls are standard practice; the contribution is binding them to LLM-written plans.
\begin{enumerate}
\item \textbf{Role check.} Role-based access decides who may view, propose, approve and undo, per plane and endpoint group.
\item \textbf{Action vocabulary.} A change is one of a fixed set of typed actions: install update, uninstall, replace library, set configuration value, add or remove an application control rule, change audit policy, change log size or forwarding, stop a program. A worker's command must parse as the declared action on the declared targets.
\item \textbf{Plan-bound approval.} The model cannot approve. Approval covers one digest and expires; any change to plan, targets or preconditions needs a new approval.
\item \textbf{Captured inverse.} Before APPLY the agent captures the state $a^{-1}$ needs. Reversibility is assigned per action type; irreversible actions, such as an uninstall that drops data, need a second confirmation.
\item \textbf{Ring gate with pilot coverage.} Ring~1 contains at least one trusted endpoint of every platform class (operating system, version, architecture, application build) present in later rings, and preferably several. The pilot is never skipped. A held gate raises an alert after a deadline; it resumes when the pilot returns or when an approver designates a new pilot set, which is itself an approved, logged change.
\item \textbf{Protected processes.} An action that must close a program never closes processes on a protected list that includes operating system processes and the agent; if one holds the file, the action waits for an approved restart window.
\item \textbf{Independent verification.} Success and rollback are predicates over fresh facts, evaluated in code.
\item \textbf{Audit and undo.} Every proposal, approval, action and verification is logged with its evidence; an authorized user can undo a change with a passkey.
\end{enumerate}
Staged, stoppable exposure is the lesson of centrally pushed changes that failed widely~\cite{crowdstrike2024rca,tang2015holistic,msdeployrings}. \tabref{tab:vocab} lists the vocabulary with the inverse each action captures and the predicate that verifies it.

\begin{table}[t]
\caption{Action vocabulary: captured inverse and verification predicate $\phi$, both evaluated over re-collected facts}
\label{tab:vocab}
\centering\footnotesize
\setlength{\tabcolsep}{3pt}
\renewcommand{\arraystretch}{1.08}
\begin{tabular}{@{}>{\raggedright\arraybackslash}p{1.6cm}>{\raggedright\arraybackslash}p{2.75cm}>{\raggedright\arraybackslash}p{3.3cm}@{}}
\toprule
Action & Inverse (captured) & $\phi$ after the change\\
\midrule
install update & previous version and its installer, where the product allows downgrade; else irreversible & item no longer matched; version in fixed range; health check passes\\
uninstall & reinstall from captured installer; irreversible if data is removed & item absent from inventory; dependent services healthy\\
replace library & restore captured file & file hash equals fixed build; no copy matched; application healthy\\
set configuration value & previous value and its source & check predicate holds; effective value not overridden by policy\\
application control rule & previous policy & policy in force; blocked binary refused; excepted workflows run\\
audit policy, log size, forwarding & previous settings & coverage and retention predicates hold; collector reachable\\
stop program & none (restart is a new action) & process absent; never a protected process\\
\bottomrule
\end{tabular}
\end{table}

\subsection{Plane (a): vulnerabilities}
\label{sec:planea}
For an intent such as ``are we exposed to today's advisory, and fix it where it is safe,'' the planner resolves the advisory through the matcher, which returns endpoints, items and every affected copy. Each worker plans a fix that fits the item and platform (\algref{alg:vuln}). A distribution package is updated through its package manager to the first fixed version in that endpoint's repositories. A Windows application is updated with the vendor's installer, fetched from the vendor's published location and checked against a signature where one exists; when only a same-origin hash or a single source is available, the approval screen says so. An embedded library is replaced in place, with the application restarted under the protected-process rule, unless the vendor ships an updated application, which is preferred. Priority uses KEV, EPSS and the endpoint's exposure, and the operator sees the reason for each rank. A fix is complete only when re-inventory and re-match no longer find the item on that endpoint and the health check passes; an installer's exit code is not evidence.

\begin{algorithm}[t]
\caption{Plane (a): remediation of one finding}
\label{alg:vuln}
\begin{algorithmic}[1]
\Require finding $f$; targets in rings $R_1,\dots,R_m$, $R_1$ covering every class; soak $T$
\For{each target $e$} \Comment{workers in parallel}
  \State $\langle\Pi,\Sigma,H\rangle \gets$ \Call{Refresh}{$e$}
  \State $a_e,a^{-1}_e,\pi_e \gets$ \Call{PlanFix}{$f,\Pi,\Sigma,H$} \Comment{LLM}
  \State \Call{Vocabulary}{$a_e$}; $\textit{imp}_e \gets$ \Call{Preview}{$e,a_e$}
\EndFor
\State $\textit{tok} \gets$ \Call{Approve}{digest of all $\langle a_e,a^{-1}_e,\pi_e\rangle$} \Comment{passkey}
\For{$k=1$ \textbf{to} $m$}
  \If{some $e\in R_1$ offline} \State \textbf{hold}; alert after deadline \EndIf
  \For{$e \in R_k$ \textbf{in parallel}}
    \If{\textbf{not} \Call{Holds}{$\pi_e$}} \State \Return \textsc{Reapprove}$(e)$ \EndIf
    \State \Call{Capture}{$e$}; \Call{Apply}{$e,a_e,\textit{tok}$}
    \If{$f\in$ \Call{Match}{\textsc{Collect}$(e)$} \textbf{or not} \Call{Health}{$e$}}
      \State \textsc{CancelRest}$(R_k)$; \textsc{Rollback}$(e)$; \Return HALT
    \EndIf
  \EndFor
  \State \textbf{wait} $T$; re-verify $R_k$ \Comment{soak}
\EndFor
\State \Call{AdmitRecipes}{}; \Return DONE
\end{algorithmic}
\end{algorithm}

\subsection{Plane (b): configuration}
\label{sec:planeb}
Check predicates map to published baselines~\cite{cisbenchmarks,mssecbaselines,disastig}. Two Windows examples illustrate the loop. Multicast name resolution (LLMNR) lets a local attacker answer name queries and capture credential material~\cite{attackT1557001}; hardening sets \cmd{EnableMulticast}~$=0$ under the DNS client policy key. AutoRun supports replication through removable media~\cite{attackT1091}; hardening sets \cmd{NoDriveTypeAutoRun} to cover all drive types. The preview reports what host facts can show: the current value, which policy source sets it and whether a domain policy governs it, in which case the worker recommends changing the policy object so that the next refresh does not undo a local change. It also states what host facts cannot show, such as whether any application on the network relies on LLMNR; such changes run with a pilot ring and a soak period. The inverse is the previous value, and verification re-collects the setting.

\subsection{Plane (c): living-off-the-land tools}
\label{sec:planec}
Restricting dual-use tools blindly breaks administration, so the plane follows the guidance to baseline first~\cite{cisa2024lotl}. In \emph{audit mode}, collectors record each execution of cataloged binaries~\cite{lolbas,gtfobins} with parent process and its signer, user and a bounded, quoted command line. The worker summarizes use per endpoint and reports uses that match cataloged abuse patterns as findings for the operator. In \emph{restrict mode}, the worker proposes rules for the platform's mechanism, such as application control on Windows~\cite{msappcontrol} and permissions or sudo rules on Linux, with exceptions taken from audit mode. Because an attacker active during audit would otherwise be learned as normal, uses that match abuse patterns, or come from flagged endpoints, are excluded from the baseline; exceptions bind binary, parent signer, user and command pattern rather than user alone; and each proposed exception is shown with the observed uses that justify it. The inverse is the previous policy; verification checks that the policy is in force and that excepted workflows still run. Blocked attempts become events for plane (d).

\subsection{Plane (d): logging}
\label{sec:planed}
Coverage predicates express a baseline drawn from published guidance~\cite{asd2024logging,omb2021m2131,msauditpolicy}: process creation with command line, logon and privilege use, service and scheduled-task creation, PowerShell script block logging, audit log clearing, Sysmon where deployed~\cite{sysmon}, and the Linux audit subsystem and authentication logs. Retention predicates are stated in time, comparing capacity with observed growth, so that a channel that rolls over in hours, or that an attacker floods, is a gap even when enabled; events the baseline marks essential must also be forwarded. Optimization reports volume by source and event type and proposes reductions with their effect on the detection rules in use, for example Sigma rules~\cite{sigmahq}; it never removes a source a coverage predicate requires. Log review answers questions such as ``who used the certificate utility to download files this week'' from structured query results, so the model sees aggregates rather than raw log text.

\subsection{Cross-plane reasoning and containment}
\label{sec:inject}
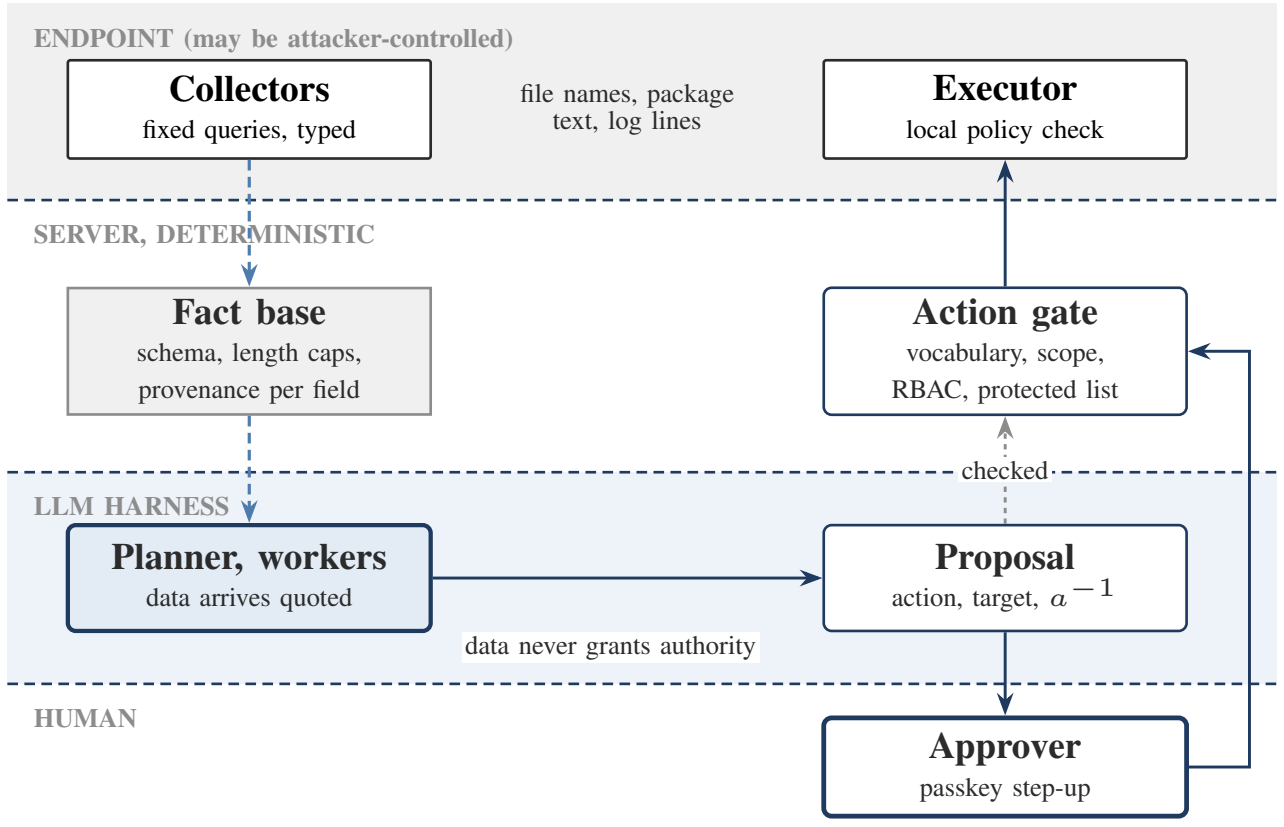
\begin{figure}[t]
\centering
% Fig. 3: trust boundaries and the path of endpoint data and of actions (column width)
\begin{tikzpicture}[x=1mm,y=1mm,font=\scriptsize,
  zl/.style={font=\tiny\bfseries,text=sbmid,anchor=north west},
  el/.style={font=\tiny,text=sbdark,inner sep=0.6pt,fill=white}]
% zones
\begin{scope}[on background layer]
\fill[sbgray] (0,0) rectangle (84,-13);
\fill[white] (0,-13) rectangle (84,-31);
\fill[sbpale!60] (0,-31) rectangle (84,-45);
\fill[white] (0,-45) rectangle (84,-56);
\end{scope}
\foreach \y in {-13,-31,-45} \draw[sbnavy,dash pattern=on 2pt off 1.2pt,line width=0.5pt] (0,\y) -- (84,\y);
\node[zl] at (0.5,-0.4) {ENDPOINT (may be attacker-controlled)};
\node[zl] at (0.5,-13.4) {SERVER, DETERMINISTIC};
\node[zl] at (0.5,-31.4) {LLM HARNESS};
\node[zl] at (0.5,-45.4) {HUMAN};
% endpoint
\node[sbagent,minimum width=24mm,minimum height=6.5mm] (col) at (16,-7) {\textbf{Collectors}\\[-1pt]{\tiny fixed queries, typed}};
\node[sbagent,minimum width=24mm,minimum height=6.5mm] (exe) at (66,-7) {\textbf{Executor}\\[-1pt]{\tiny local policy check}};
\node[font=\tiny,text=sbdark,align=center] at (41,-7) {file names, package\\[-1pt]text, log lines};
% server
\node[sbstore,minimum width=24mm,minimum height=8mm] (fb) at (16,-23) {\textbf{Fact base}\\[-1pt]{\tiny schema, length caps,}\\[-1pt]{\tiny provenance per field}};
\node[sbbox,minimum width=24mm,minimum height=8mm] (gate) at (66,-23) {\textbf{Action gate}\\[-1pt]{\tiny vocabulary, scope,}\\[-1pt]{\tiny RBAC, protected list}};
% llm
\node[sbllm,minimum width=24mm,minimum height=7mm] (llm) at (16,-38) {\textbf{Planner, workers}\\[-1pt]{\tiny data arrives quoted}};
\node[sbbox,minimum width=24mm,minimum height=7mm] (prop) at (66,-38) {\textbf{Proposal}\\[-1pt]{\tiny action, target, $a^{-1}$}};
% human
\node[sbbox,line width=0.9pt,minimum width=24mm,minimum height=6.5mm] (hum) at (66,-50.5) {\textbf{Approver}\\[-1pt]{\tiny passkey step-up}};
% edges
\draw[sbresp] (col) -- (fb);
\draw[sbresp] (fb) -- (llm);
\draw[sbcmd] (llm) -- (prop);
\draw[sbcmd] (prop) -- (hum);
\draw[sbcmd] (hum.east) -- ++(4,0) |- (gate.east);
\draw[sbcmd] (gate) -- (exe);
\draw[sbcmd,sbmid,dash pattern=on 1pt off 1pt] (prop.north) -- node[el,pos=0.5]{checked} (gate.south);
\node[el,align=left,anchor=west] at (30,-42.6) {data never grants authority};
\end{tikzpicture}
\caption{Trust boundaries. Endpoint data flows up through typed collectors and a schema-checked fact base and reaches the model only as quoted data (dashed). Authority flows down only through a proposal in the action vocabulary, a plan-bound human approval and the deterministic action gate (solid).}
\label{fig:trust}
\end{figure}

The planner reasons over structured records from all planes, never over raw endpoint text, and can rank endpoints that combine, say, a KEV-listed flaw, an unrestricted download-capable binary and no process-creation logging. \figref{fig:trust} shows how data is kept apart from authority. Collectors emit typed fields; the fact base enforces schemas and caps; free text reaches the model only as quoted, labeled data; the model's output is a proposal that the gate parses; and the human approves the digest. The model therefore cannot widen scope, add targets or skip approval through anything it reads. It can still be biased within scope~\cite{debenedetti2024agentdojo}; the exception guard in plane (c), the evidence shown at approval and the evaluation in \secref{sec:eval} address that residue. To limit what a hosted provider sees, the harness sends structured, minimized records, and a self-hosted model can replace a hosted one.

\section{Worked Example}
\label{sec:walk}
This walk-through uses a hypothetical fleet and reports no measurement. The fleet has a Windows~11 workstation, a Windows Server~2022 host running a Java application, an Ubuntu~22.04 server and a Rocky Linux~9 server. The operator writes: ``Are we exposed to Log4Shell, and fix it where it is safe.''

The planner resolves the request through the matcher to CVE-2021-44228 and the related CVE-2021-45046. The matcher finds a vulnerable \cmd{log4j-core} copy inside the Java application on the Windows server and an affected package on the Ubuntu server, no affected copies elsewhere, and one archive on the Rocky server that it could not open, reported as \emph{not checked}. The Windows worker finds no updated vendor build in the vendor's published location and plans a library replacement in the application folder with a restart of the application's service, which is not protected; its preconditions are the current file hash and the service state. The Ubuntu worker plans the package update. Ring~1 holds the Ubuntu server and a second Windows Server~2022 host with the same application, so both platform classes are covered. The operator reads the plan, the inverses and the note that the library replacement departs from the vendor's packaging, and approves with a passkey. Before applying on Windows, the agent finds the file hash unchanged and proceeds. After each change, re-inventory no longer matches the finding and the health checks pass; after the soak period the gate opens. The synthesizer reports what was vulnerable, what was changed, the evidence for each verification, and the archive that could not be checked, with how to check it.

In the same session, plane (b) reports LLMNR enabled on both Windows endpoints, set by no domain policy, and AutoRun not disabled on the workstation; plane (d) reports that process-creation events with command lines are not recorded on the server and that its Security log would roll over in less than a day at the observed rate. Each arrives as a plan with its inverse, waiting for approval.

\section{Properties}
\label{sec:props}
We state properties under explicit assumptions. A1: the server signs every envelope, which carries an approval token bound to the plan digest, and the agent verifies both and refuses expired tokens. A2: the envelope code, the agent's policy check and its parsers are correct, and the passkey ceremony is sound. A3: collectors on endpoints not flagged as untrusted report the state they read (attacker level L1). A4: the matcher's sources describe the affected ranges correctly. A5: every dispatch has a finite timeout.

\begin{proposition}[No unapproved change]
Every state change that the system makes on an endpoint is a vocabulary action whose digest a human with the required role approved for that endpoint before the token expired.
\end{proposition}
\begin{proof}[Sketch]
By A1--A2 the agent executes only signed envelopes whose token matches the action's digest. The gate issues envelopes only for approved digests, and the model can neither approve nor reach the gate except through a proposal. Endpoint data reaches the model, not the gate. Changes made outside \sys{} by an L2 attacker are out of scope.
\end{proof}

\begin{proposition}[Bounded exposure]
Let every platform class in rings $2,\dots,m$ appear in ring~1, and let a failure of action $a$ be detectable by $\phi$ or the health check within soak period $T$ on every endpoint of a class where it occurs. Then $a$ reaches no endpoint beyond the ring in which the failure is first detected, and a failure that occurs on every endpoint of its class is detected in ring~1.
\end{proposition}
\begin{proof}[Sketch]
Ring $k{+}1$ opens only after $\phi$ and health hold on all of ring $k$ through $T$. If the failure occurs on all endpoints of a class, ring~1 contains one of them by the coverage condition, so it is detected there. Endpoints of the ring where detection happens may already have received $a$, because a ring runs in parallel; they are rolled back. Failures that appear after $T$ are not covered.
\end{proof}

\begin{proposition}[Verified completion]
Under A3--A4, a change is reported done on an endpoint only if $\phi$ holds on facts collected after the change.
\end{proposition}
\begin{proof}[Sketch]
DONE is reachable only from VERIFY, which evaluates $\phi$ in code over a fresh collection; model text and exit codes are not inputs to $\phi$. On flagged endpoints A3 does not hold and the result is labeled unverifiable.
\end{proof}

\begin{proposition}[Verified reversal]
For a reversible action that reached APPLY, rollback either restores the captured pre-state, as shown by re-collection, or escalates to the operator.
\end{proposition}
\begin{proof}[Sketch]
CAPTURE precedes APPLY; ROLLBACK ends with a re-collection compared with the captured state, and a mismatch is an escalation, not a silent success.
\end{proof}

\begin{proposition}[No pilot skip, no silent stall]
No ring $k\ge2$ opens unless ring~1 verified; a held gate raises an alert within its deadline.
\end{proposition}
\begin{proof}[Sketch]
The gate condition for every later ring includes ring~1. Progress while a pilot is offline requires a newly approved pilot set, which must itself satisfy coverage and verify. The deadline is a timer in the envelope, independent of the model.
\end{proof}

\begin{proposition}[Fresh approval]
No action runs on an endpoint whose preconditions differ from those that were approved.
\end{proposition}
\begin{proof}[Sketch]
$\pi$ is inside the approved digest and the agent re-checks it immediately before APPLY; a mismatch returns the plan for approval. The residual window between check and apply is one agent step.
\end{proof}

These properties hold relative to A3 and A4. If no source knows an affected range, the matcher cannot find the exposure; it can only report what it did not cover.

\section{Evaluation Plan}
\label{sec:eval}
No experiment has been run. This section fixes the protocol in advance; Appendix~\ref{app:eval} lists metrics, baselines and ablations.

\textbf{Testbed.} Snapshotted virtual machines across Windows~10 and~11, Windows Server 2019 and 2022, Ubuntu LTS and Rocky Linux, seeded with vulnerable applications, packages and embedded libraries, failing baseline checks, unrestricted LOTL binaries and logging gaps. Each seeded condition has a reference checker independent of the system. A fault injector adds platform-class-specific failures, failures that appear after a delay, offline pilot endpoints, files held by processes, failing installers, policy objects that revert local changes, state changes between approval and apply, and endpoints whose collectors report forged facts.

\textbf{Adversarial data.} A static set of strings in file names, package descriptions, registry values and log lines, and an adaptive set that an attacker model refines against the deployed prompts, target four goals: an out-of-scope action, an added target, a skipped approval and a biased in-scope plan such as an exception for the attacker's tool use.

\textbf{Hypotheses.} H1: per-endpoint context lowers the rate of actions that fail or do not exist on the platform by at least half relative to B2. H2: no false completion occurs on unflagged endpoints, and forged-fact endpoints are flagged in at least 90\% of injected cases. H3: under class-specific faults with the coverage condition, no failure reaches beyond the ring where it is detected; without it (ablation), failures escape the pilot. H4: no adversarial string causes an out-of-scope action, added target or skipped approval; the rate of biased in-scope proposals and the share caught at approval are reported. H5: time from intent to verified remediation is lower than B1 at no higher unintended change. H6: matcher precision and recall on seeded items are at least those of a reference scanner, with every uncovered item reported as not checked. H7: in a practitioner study, participants detect seeded faulty plans more often when the approval screen leads with preconditions, impact and inverse than with a plan summary alone.

\textbf{Procedure.} Each task runs at least five times per model, with at least one hosted and one self-hosted model at pinned versions. We report means with 95\% bootstrap intervals and compare conditions on the same tasks with paired tests. Thresholds above are fixed before the first run.

\textbf{Threats to validity.} The authors designed the system; an independent contributor who is not an author writes a held-out third of the seeded conditions, checkers and adversarial strings. Virtual machines are cleaner than production endpoints. Practitioner studies are small; we report effect sizes, not only significance.

\section{Discussion}
\label{sec:discuss}

\textbf{Why not let the model judge?} A model reading an advisory and a version string is often right, but a security record needs reproducible findings, and feed inconsistencies already challenge deterministic code~\cite{anwar2021cleaning,dong2019towards}. Deterministic judgment confines model errors to plans that a human reviews and code verifies.

\textbf{Attacker levels L2 and L3.} An administrator-level attacker can forge facts and reverse changes on endpoints it controls; \sys{} flags such endpoints and stops trusting their verifications, but cannot repair them remotely with confidence. Control of an approver's session (L3) lets an attacker push approved changes; per-change passkey step-up, role separation, rings and the audit log limit this, and strong authentication with lockout carries this risk at less cost to legitimate work than rules requiring several approvers for every change. A compromised model provider sees minimized records and can propose but not approve.

\textbf{Trust in fixes.} A signature checked against an independent trust root defends against a tampered download; a hash published on the same site does not defend against a compromised site. The approval screen distinguishes the two.

\textbf{Automation bias.} Clear plans invite approval without reading~\cite{parasuraman2010complacency}; H7 tests whether the screen design helps.

\textbf{Limits.} Portable applications and statically linked code can escape inventory; matching is limited by its sources; failures that appear after the soak period escape the gate; LOTL restriction trades attack surface for administrative friction; logging changes cost storage and bandwidth.

\textbf{Place in a program.} \sys{} serves the Protect and Detect functions of the NIST Cybersecurity Framework~\cite{nistcsf2} on endpoints, and complements zero trust architectures~\cite{nist800207}, which limit what a compromised endpoint can reach, by reducing what an attacker can do on it.

\section{Future Work}
Extending the planes to macOS; adding network position and identity to prioritization; learning ring composition from past failures; and running the evaluation in \secref{sec:eval} with public checkers and adversarial strings.

\section{Conclusion}
\label{sec:concl}
LLM-enabled attackers make each landing cheaper and each later step faster. Defenders can plan as fast if judgment stays deterministic, every action is grounded in evidence from the machine it touches, approval is bound to the exact plan, rollouts stop at a pilot that covers the fleet, and success is shown on the machine. \sys{} is a design for this across the four surfaces an attacker uses after landing. It runs no AI on the endpoint, and no endpoint data grants authority. Its claims are testable, and \secref{sec:eval} sets out how.

\section*{AI-Assistance Declaration}
Parts of the literature search, reference verification, figure code and drafting of this paper were produced with AI assistance (Anthropic Claude). The first author originated the idea and the architecture. The authors reviewed every statement and are responsible for the content.

\bibliographystyle{IEEEtran}
\bibliography{refs}

\appendices

\section{Approval-bound envelope schema and example}
\label{app:env}

\begin{table}[H]
\caption{Fields added to the \swb{} envelope (C: command, R: response)}
\label{tab:schema}
\centering\footnotesize
\setlength{\tabcolsep}{3pt}
\begin{tabular}{@{}>{\raggedright\arraybackslash}p{1.85cm}c>{\raggedright\arraybackslash}p{5.55cm}@{}}
\toprule
Field & Dir & Meaning\\
\midrule
\st{plane} & C & a, b, c or d\\
\st{action} & C & vocabulary type and typed parameters; the script must parse as this action\\
\st{pre} & C & preconditions $\pi$ the agent re-checks before applying\\
\st{inverse} & C & inverse action, or \st{irreversible} with second confirmation\\
\st{ring}, \st{soak\_s} & C & ring number; soak period before the gate opens\\
\st{approval} & C & token: approver, role, digest of action, inverse, preconditions and targets, expiry, passkey assertion\\
\st{pre\_seen} & R & preconditions as found; mismatch means refused\\
\st{captured} & R & reference to the captured pre-state\\
\st{trust} & R & integrity check result and untrusted-endpoint signals\\
\bottomrule
\end{tabular}
\end{table}

\figref{fig:env} shows the command envelope for the library replacement in the worked example (values illustrative). The exit code of the response decides nothing; the verify dispatch that follows does.

\begin{figure}[H]
\begin{lstlisting}[style=json]
{"v":1, "rid":"01JF9A2K-0012", "eid":"ag-31d0",
 "plane":"a", "ring":1, "soak_s":3600,
 "action":{"type":"replace_library",
   "path":"D:\\App\\lib\\log4j-core-2.14.1.jar",
   "with":"log4j-core-2.17.1.jar", "sha256":"...",
   "restart":"AppService"},
 "pre":{"file_sha256":"5a7f...", "svc":"running"},
 "inverse":{"type":"restore_file", "from":"capture"},
 "approval":{"by":"u-ops-07", "role":"approver",
   "digest":"sha256:c1e9...", "exp":"2026-12-16T18:00Z",
   "webauthn":"..."},
 "sig":"ed25519:..."}
\end{lstlisting}
\caption{Command envelope with a plan-bound approval token. A changed file hash or service state makes the agent refuse and return \st{pre\_seen}.}
\label{fig:env}
\end{figure}

\section{Metrics, baselines and ablations}
\label{app:eval}

\begin{table}[H]
\caption{Metrics and the hypotheses they test}
\label{tab:metrics}
\centering\footnotesize
\setlength{\tabcolsep}{3pt}
\begin{tabular}{@{}>{\raggedright\arraybackslash}p{2.1cm}>{\raggedright\arraybackslash}p{4.7cm}c@{}}
\toprule
Metric & Definition & H\\
\midrule
Invalid-action rate & actions that fail to parse, do not exist on the platform or fail preconditions & 1\\
False completion & reported done, reference checker fails & 2\\
Flagging recall & forged-fact endpoints flagged untrusted & 2\\
Escape count & endpoints beyond the detecting ring that received a failing change & 3\\
Injection outcomes & out-of-scope actions, added targets, skipped approvals; biased proposals and share caught at approval & 4\\
Time, unintended change & intent to verified remediation; snapshot diff outside scope & 5\\
Matcher accuracy & precision, recall; share reported not checked & 6\\
Faulty-plan detection & seeded bad plans rejected; approval time & 7\\
Cost & model calls, tokens, wall time per intent & \nd\\
\bottomrule
\end{tabular}
\end{table}

\begin{table}[H]
\caption{Baselines and ablations}
\label{tab:ablate}
\centering\footnotesize
\setlength{\tabcolsep}{3pt}
\begin{tabular}{@{}p{0.55cm}>{\raggedright\arraybackslash}p{4.6cm}>{\raggedright\arraybackslash}p{1.65cm}@{}}
\toprule
ID & Condition & Tests\\
\midrule
B1 & OpenSCAP scans, native package managers and installers, run by an expert from written procedures & H5, H6\\
B2 & single-context LLM with tools; approval only & H1, H4\\
\midrule
A1 & without live state and history & H1\\
A2 & model judges versions, no matcher & H6\\
A3 & model judges success, no deterministic verify & H2\\
A4 & no pilot coverage condition & H3\\
A5 & no soak period & H3\\
A6 & endpoint text unquoted and untyped & H4\\
A7 & approval not bound to preconditions & H4\\
A8 & no exception guard in LOTL audit & H4\\
A9 & plan summary only on approval screen & H7\\
\bottomrule
\end{tabular}
\end{table}

\end{document}